\documentclass[a4paper,11pt]{article}
\usepackage{jheppub} 
\usepackage{tikz}
\usepackage{ifthen}
\usetikzlibrary{matrix,calc}
\usepackage{lineno}
\nolinenumbers
\usepackage{graphicx} 
\usepackage[compatibility=false]{caption}
\usepackage{subcaption}  
\usepackage{pgfplots}  
\pgfplotsset{compat=1.18}  
\usepackage{float}
\usepackage[table]{xcolor}

\arxivnumber{2612.15858} 

\title{\boldmath A comparison of machine-learning methods to identify rare PeV cosmic-ray photons in simulated fluorescence-detector data}

\author[a]{A.L. Christopherson,\note{Corresponding author.}}
\author[a]{J. Zvirzdin,}
\author[a]{L. Pavlicek,}
\author[a]{R.J. D'Avignon,}
\author[a]{and C. Jui}

\affiliation[a]{High-Energy Astrophysics Institute and Department of Physics 
and Astronomy, University of Utah,\\ 270 S 1400 E, Salt Lake City, Utah 84112, USA}

\emailAdd{anna.christopherson@utah.edu}

\abstract{
Recent detections of PeV gamma rays from Galactic sources have motivated searches for cosmic-ray photon primaries in fluorescence-detector (FD) data. However, identifying these rare events in datasets is challenging because photon-induced showers and hadronic air showers overlap in reconstructed observables. Machine-learning methods allow us to combine correlated shower features, but the classification performance and reproducibility of these models must be validated before applying them to real data. In this work, we created a simulated FD dataset designed to reproduce reconstructed feature distributions under controlled conditions. We trained decision trees, ensemble methods (random forest and AdaBoost), and two fully connected neural networks (FCNNs) on this dataset, with one FCNN developed with generative-AI assistance and one without. We then evaluated their performance and reproducibility in a separate computing environment. We find that random forests provide the highest precision and strong background rejection, with unchanged aggregate performance across repeated runs on separate hardware. In contrast, the neural network built without AI assistance achieves the highest recall and balanced accuracy but shows a larger shift between repeated runs than the tree-based methods. These results establish practical benchmarks for machine-learning approaches to fluorescence-detector photon searches.
}


\begin{document}
\maketitle
\flushbottom

\section{Introduction}
\label{sec:intro}

Galactic cosmic rays reach at least PeV energies, yet the astrophysical sources responsible for accelerating particles to these energies remain uncertain~\cite{deOnaWilhelmi2024,morlino2025}. Unlike charged cosmic rays, which are deflected by magnetic fields during propagation, photon primaries are electrically neutral and therefore propagate rectilinearly and retain their arrival directions, making them useful tracers of extreme Galactic accelerators. 

\begin{figure}[b]
    \centering
    \includegraphics[width=0.55\textwidth]{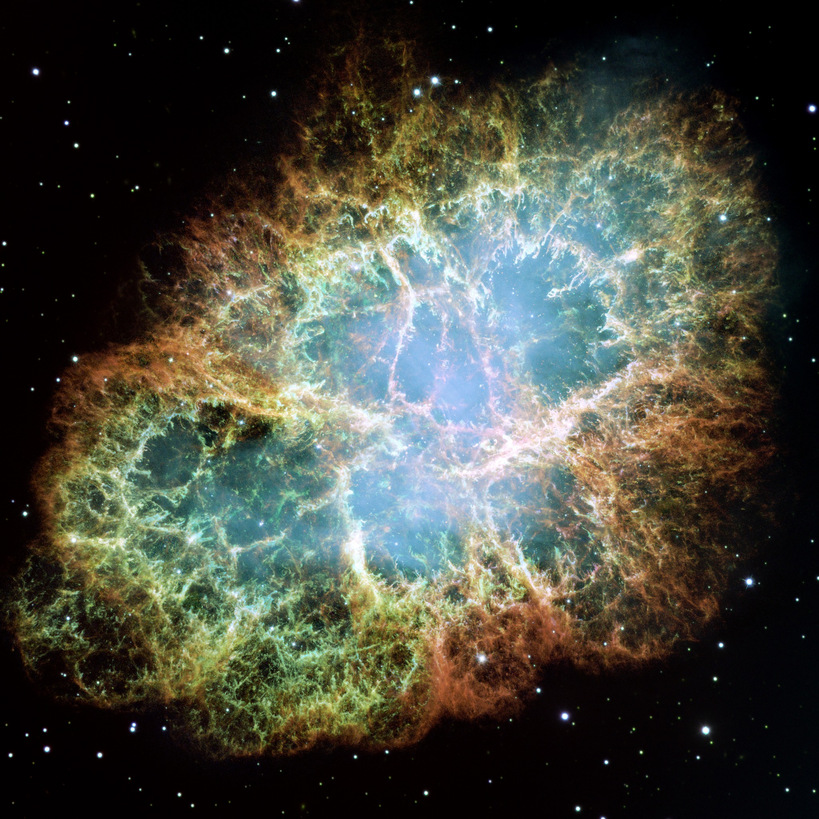}
    \caption{
    The Crab Nebula, a Galactic supernova remnant and pulsar wind nebula, is a confirmed source of gamma rays extending into the PeV range. LHAASO detections of PeV photons from the Crab provide a concrete basis to search for photon primaries at comparable and even higher energies. Image credit: NASA, ESA and Allison Loll/Jeff Hester (Arizona State University). Acknowledgment: Davide De Martin (ESA/Hubble).~\cite{esa_hubble_crab}.
    }
    \label{fig:crab_nebula}
\end{figure}

PeV gamma rays have now been observed from several Galactic sources. In 2021, the Tibet AS$\gamma$ experiment reported the first diffuse gamma-ray emission from the Galactic plane extending toward the PeV scale~\cite{tibet_asgamma}, which provides evidence for Galactic accelerators operating beyond the traditional TeV regime. Shortly thereafter, the Large High Altitude Air Shower Observatory (LHAASO) reported photons with energies up to $\sim$$1.4\,$PeV from multiple Galactic sources~\cite{lhaaso_nature}, including emission from the Crab Nebula (Figure~\ref{fig:crab_nebula}) beyond 1\,PeV~\cite{lhaaso_crab}. Oka et al.\ (2025) estimate that the Crab Nebula can accelerate particles to PeV energies, which is consistent with extreme particle energies inferred from its broadband emission~\cite{oka2025}. These and other results identify several candidate Galactic accelerators, also known as PeVatrons, and motivate reliable methods for identifying PeV photon primaries in fluorescence-detector data ~\cite{liu2017, bell2004, drury2012}. 

PeV photon primaries are expected to be extremely rare compared with hadronic cosmic rays ~\cite{ta_photon_limit,auger_photon_limit}, and photon- and nucleus-induced showers can produce overlapping reconstructed FD observables, including $X_{\max}$ and shower–detector geometry parameters ~\cite{vankov2002}. Photon identification is therefore a rare-event classification problem in which retaining true photons must be balanced against rejecting hadronic backgrounds. 

It is important to note that in analyses guided by a priori source hypotheses, i.e., predefined astrophysical targets, we favor high photon recall at the initial candidate-selection stage. A true photon rejected at this stage cannot be recovered later, whereas some residual hadronic contamination can be mitigated in later steps, including directional correlation with candidate PeVatron sources. We therefore favor an inclusive initial photon sample while monitoring precision and hadronic rejection.

Machine-learning (ML) methods are well suited to FD-based photon searches because they can combine information from multiple correlated observables that individually provide limited separation. Related work in gamma-ray astronomy has also applied ensemble machine-learning methods to Cherenkov-event reconstruction~\cite{pagliaro2023}. In rare-event searches, variations in model initialization, training, or computing environment can change the resulting candidate sample. Stability checks are therefore needed to assess whether a photon selection remains consistent across repeated analyses.

In this work, we compare several ML methods in a controlled setting using a toy dataset designed to reproduce the distributions and correlations of reconstructed FD observables. Our goal is not to identify a universally optimal classifier but to characterize the trade-offs among photon recall, precision, selectivity, balanced accuracy, and run-to-run stability, with an emphasis on high recall for the initial selection of photon candidates.

\section{Simulated dataset and evaluation metrics}
\label{sec:toydata}

In this section, we describe the construction of the simulated dataset, the fixed training and test samples, and the metrics used to assess classification performance and run-to-run stability.

\subsection{Toy dataset construction}

To compare ML methods under controlled conditions, we created a toy dataset designed to mimic reconstructed FD observables from Monte Carlo simulations. The toy dataset is sampled from Monte Carlo-simulated FD data to provide a common benchmark without using real FD data and is not intended to replace a full detector simulation.

The classification task is binary: photon-induced air showers are distinguished from a combined nuclear (hadronic) background. Photons are treated as the positive class throughout this work. The toy sample is intentionally enriched in photons relative to an astrophysical dataset, so its class proportions should not be interpreted as an expected physical photon fraction.

The toy dataset contains 20 reconstructed features derived from standard Monte Carlo FD reconstruction quantities. These features include geometric parameters, longitudinal shower-development variables, fit-quality metrics, light-composition fractions, and detector-response quantities. A full description of all input features is provided in appendix~\ref{app:features}. We used predefined training and independent test sets containing 565,153 events and 188,385 events, respectively. The independent test set contains 24,853 photons and 163,532 nuclei events, with the latter evenly distributed among protons, helium, iron, and nitrogen. All classifiers used the same fixed test sample.

The toy events were generated using a quantile-based procedure that reproduces the marginal feature distributions while approximately preserving their dependence structure. Each feature is first transformed to a standard normal variable using its empirical cumulative distribution function,

\begin{equation}
Z_i = \Phi^{-1}\!\left(F_{X_i}(X_i)\right),
\end{equation}

The transformed variables define a Gaussianized multivariate space, from which new samples are drawn using the estimated covariance matrix, $\Sigma$:

\begin{equation}
\mathbf{Y}_{\mathrm{toy}} \sim \mathcal{N}(\mathbf{0},\,\Sigma).
\end{equation}

The generated samples are then mapped back to the original feature space using the inverse quantile transformation,

\begin{equation}
X_{\mathrm{toy}_i} = F_{X_i}^{-1}\!\left(\Phi(Y_{\mathrm{toy}_i})\right).
\end{equation}

This procedure approximately preserves the original one-dimensional feature distributions and their correlations. It was applied separately to photons and each type of nuclei before the samples were combined for classification, producing independent FD-like realizations for reproducible comparisons between models.

We split the toy dataset into a training set (75\%) and an independent test set (25\%). The baseline models---AdaBoost (AB), Decision Tree (DT), and Random Forest (RF)---were trained directly on the full 75\% training set. For the Fully Connected Neural Networks (FCNNs), the training set was further divided into a 90\% training split and a 10\% validation set. This internal validation split was used to monitor validation loss, adjust the learning rate, and apply early stopping during training to avoid overfitting. The 25\% independent test set was only used to evaluate final model performance. Detailed FCNN preprocessing is given in appendix~\ref{app:hyperparameters}.

\subsection{Classification metrics}

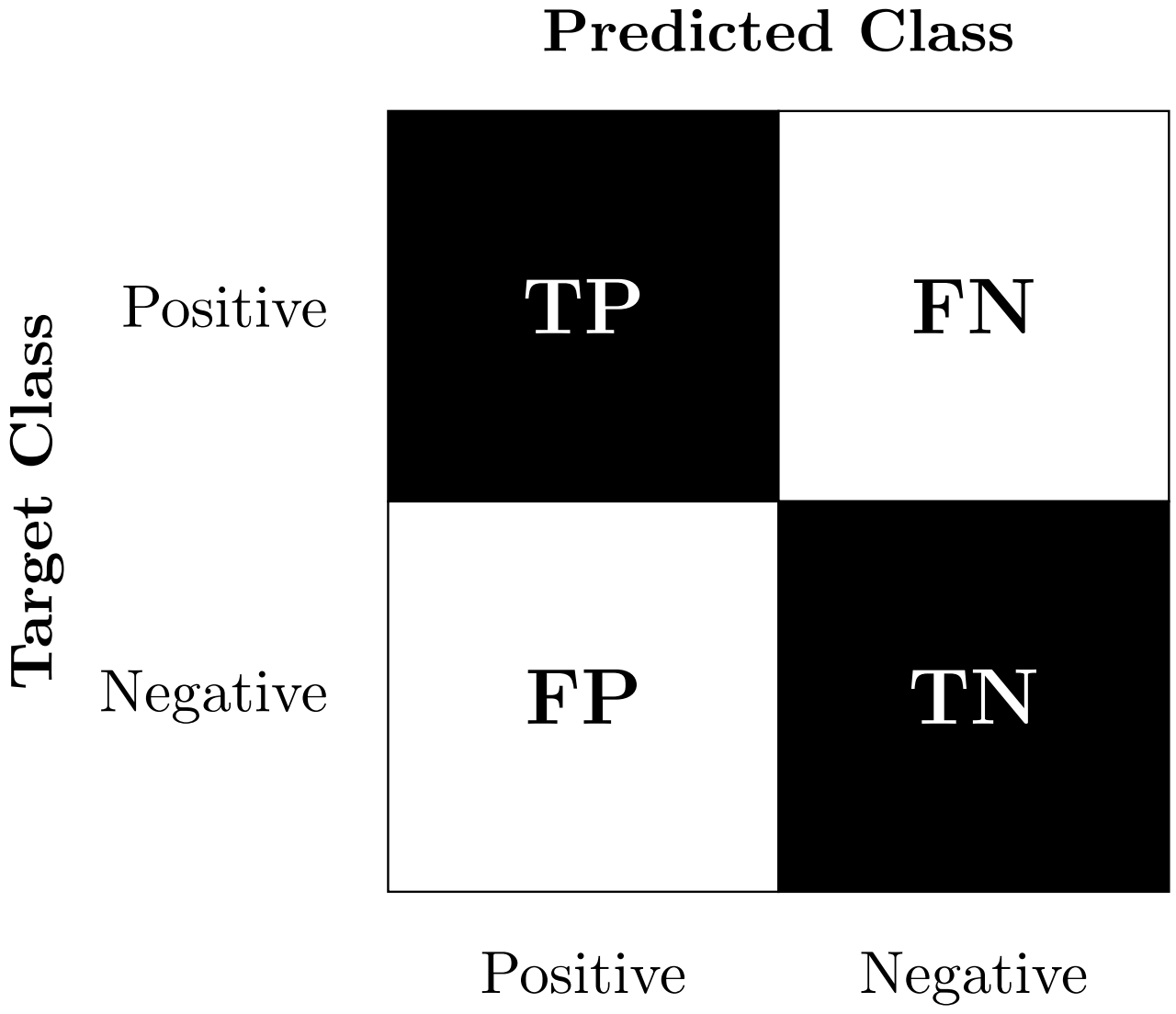
\begin{figure}[tbp]
    \centering
    \resizebox{0.6\textwidth}{!}{\def\myConfMat{{
{"TP", "FN"}, 
{"FP", "TN"},
}}

\def\numClasses{2} 
\def\myScale{2.5} 

\begin{tikzpicture}[scale = \myScale]
\tikzset{vertical label/.style={rotate=90,anchor=center}}

\newcommand{\getName}[1]{%
    \ifcase#1 Positive\or Negative\fi%
}

\foreach \y in {1,...,\numClasses} 
{
    \node [anchor=east] at (0.4, -\y) {\getName{\numexpr\y-1\relax}}; 
    
    \foreach \x in {1,...,\numClasses}  
    {
        \begin{scope}[shift={(\x, -\y)}]
            \pgfmathparse{\myConfMat[\y-1][\x-1]}
            \let\r\pgfmathresult
            
            \ifnum\x=\y 
                \def\fillcol{black} \def\txtcol{white} 
            \else 
                \def\fillcol{white} \def\txtcol{black} 
            \fi

            \node[
                draw, 
                fill=\fillcol,
                text=\txtcol, 
                align=center, 
                minimum size=10mm * \myScale, 
                inner sep=0, 
                font=\Large\bfseries,
                ] (C) {\r}; 
            
            \ifnum\y=\numClasses
                \node [anchor=north] at (0, -0.6) {\getName{\numexpr\x-1\relax}};
            \fi
        \end{scope}
    }
}   

\node [vertical label] at (-0.4, -1.5) {\textbf{Target Class}};
\node [anchor=south] at (1.5, -0.4) {\textbf{Predicted Class}};

\end{tikzpicture}}
    \caption{Binary confusion matrix convention used in this work.}
    \label{fig:confusion-matrix-definition}
\end{figure}

We evaluate model performance on the reserved toy test set using standard binary classification metrics derived from the confusion matrix shown in Figure~\ref{fig:confusion-matrix-definition}. The cells along the diagonal (black) represent correct classifications: True Positives (TP) and True Negatives (TN). The off-diagonal cells (white) indicate misclassifications: False Positives (FP) and False Negatives (FN).

The \textit{recall} (also called the true positive rate, TPR) measures the fraction of real photon events that are correctly identified:
\begin{equation}
\mathrm{Recall} = \mathrm{TPR} = \frac{\mathrm{TP}}{\mathrm{TP} + \mathrm{FN}}.
\end{equation}

The \textit{precision} (positive predictive value, PPV) measures the fraction of predicted photon candidates that are true photons:
\begin{equation}
\mathrm{Precision} = \mathrm{PPV} = \frac{\mathrm{TP}}{\mathrm{TP} + \mathrm{FP}}.
\end{equation}

The \textit{selectivity} (also called specificity or true negative rate, TNR) measures the fraction of hadronic events correctly rejected:
\begin{equation}
\mathrm{Selectivity} = \mathrm{TNR} = \frac{\mathrm{TN}}{\mathrm{TN} + \mathrm{FP}}.
\end{equation}

The \textit{balanced accuracy} (BA) accounts for class imbalance by averaging the photon recall and hadron selectivity:
\begin{equation}
\mathrm{BA} = \frac{1}{2} \left( \mathrm{Recall} + \mathrm{Selectivity} \right).
\end{equation}

These metrics reflect the priorities of our initial photon-candidate selection. We emphasize recall because a rejected photon cannot be recovered at a later stage. Precision characterizes the composition of the photon sample, selectivity measures the rejection of hadronic events, and balanced accuracy summarizes performance across both classes. Because precision depends on how many photons versus hadrons are present in the evaluated population, and because the toy test set is intentionally enriched in photons relative to a real FD dataset, the reported precision values apply to this test-set composition and should not be interpreted as the expected precision of a real photon search.

In addition to classification performance, we compare the stability of each model across a repeated run. Zhuang et al.\ note that \textit{reproducibility} is used according to varying standards, whereas \textit{replicability}---a subcategory of reproducibility---refers to the ability to reproduce results under the same experimental framework~\cite{zhuang2021}. Zhuang et al.\ further distinguish between sources of randomness, like initialization, from implementation factors involving software and hardware. Following this distinction, we compare paired model runs performed with the same data and model definitions in different computing environments and report changes in their confusion matrices and derived metrics.

\section{Machine-learning models}
\label{sec:models}

To compare model performance, we consider a representative set of widely used classifiers. These include tree-based methods (a single decision tree and two standard ensemble techniques) as transparent and robust baselines. We also include two fully connected neural networks (FCNNs), implemented using two different development approaches: one AI-assisted and one manually coded. While less transparent, FCNNs are high-capacity models that can be sensitive to subtler correlated structures but may be systemically affected by extraneous factors (initialization, optimization settings, hardware effects) that must be checked with care.

All five models used the same 20 input features and the same predefined training and test sets. Each model was rerun once in a second PC environment using the same program and fixed data; the suffix ``-R'' denotes these repeated runs.

\subsection{Decision tree (DT)}
\label{sec:dt}

A decision tree is a supervised classifier that applies a sequence of binary splits on input features, forming a tree of decision rules that map events to class labels~\cite{breiman1984,mienye2024}. It can be viewed as a multivariate extension of cut-based selection.

Decision trees are well suited to tabular physics data: they require minimal preprocessing, capture nonlinear feature interactions, and are directly interpretable through their split structure. This makes them useful for diagnosing which observables drive classification. Their main limitation is high variance. Deep trees can overfit statistical fluctuations, and small changes in training data can produce artificial structures.

In this study, all tree-based models were implemented with \texttt{scikit-learn}. For the decision tree model, we use a tree limited to 15 leaf nodes to control overfitting. 

\subsection{AdaBoost (AB)}
\label{sec:ab}

AdaBoost is an ensemble method that combines multiple weak learners, here shallow decision trees, through a sequential reweighting procedure~\cite{freund1997,roe2005,coadou2022}. Each stage increases the weight of previously misclassified events, forcing subsequent learners to focus on harder cases. The final prediction is a weighted vote of all learners.

This approach can improve performance when misclassified events contain meaningful structure, but it may be sensitive to noise and strong class overlap, as difficult events may not be intrinsically separable.

For the AdaBoost model in this study, we used a decision-tree estimator with a maximum depth of 15 and set the maximum number of estimators to 20. The learning rate was kept at 1.0; tests with alternative learning rates produced only minor changes in performance. 

\subsection{Random forest (RF)}
\label{sec:rf}

A random forest is an ensemble of decision trees trained on randomized versions of the dataset \cite{breiman2001}. Each tree is built from a bootstrap resample, and splits consider only a random subset of features. Final predictions are obtained by majority vote.

This combination reduces the variance of individual trees while preserving their ability to model nonlinear relationships. As a result, random forests are robust to noise and typically provide stable performance on tabular datasets. They also provide feature-importance measures that aid interpretation.

The trade-off is reduced transparency compared to a single tree and increased computational cost.
To limit overfitting and computational time, the random forest contained 10 trees, each capped at 15 leaf nodes. 

\subsection{Fully connected neural networks (FCNN1 and FCNN2)}
\label{sec:fcnn}
Both FCNNs were implemented in PyTorch as feed-forward multilayer perceptrons~\cite{goodfellow2016deep}, with 20 inputs, four hidden layers of widths 256, 128, 64, and 32, and a two-node output layer. Both use ReLU activations and dropout with probability $p=0.6$ after each hidden layer. FCNN1 additionally uses batch normalization~\cite{ioffe2015batch} and Kaiming normal initialization; the first stabilizes training by normalizing layer activations, the second preserves signal variance across layers and reduces the risk of vanishing or exploding gradients. In contrast, FCNN2 omits batch normalization and uses the default PyTorch initialization. More architectural details are summarized in appendix~\ref{app:hyperparameters}.

The preprocessing and optimization pipelines likewise differ. FCNN1 uses a stratified 90/10 training--validation split, with random oversampling of the photon class in the training subset. FCNN2 uses a 90/10 split without stratification, and there is no class resampling. FCNN1 fits its standardization parameters on the balanced training sample; FCNN2 fits them on the full predefined training-side sample, including the validation events. Both models set explicit random seeds to improve reproducibility. 

The networks use a specialized loss function, focal loss~\cite{lin2020}. Building on the popular cross-entropy loss, focal loss weights more heavily the events that are difficult to classify. This emphasizes photons—whose air showers often resemble hadronic ones—while filtering out the majority of hadronic events that are easily distinguished from gamma rays. Additional details regarding implementation are in appendix~\ref{app:hyperparameters}.

Both models ran training for a maximum of 50 epochs in batches of 32 on a GPU with automatic mixed precision. The Adam optimizer  was used to adjust the model toward minimal loss, and we dynamically reduced the learning rates when the models showed a plateau in performance on the validation set, using a \texttt{ReduceLROnPlateau} scheduler with reduction factor 0.1 and patience 3. To fight overfitting, early stopping was applied to halt training once improvements became insignificant. The best validation-loss state was retained, and final photon labels were obtained from the saved photon probabilities using the common threshold 0.30, which was chosen to favor recall but not at the adverse expense of the other metrics.

One implementation detail affects the interpretation of FCNN2. The program does not explicitly switch the model to evaluation mode during validation and final inference; dropout therefore remains active when its probabilities are generated. The FCNN2 results reported here are retained as outputs of the implemented pipeline and represent single stochastic forward evaluations. This limitation is discussed in more detail in section~\ref{sec:discussion}.

\section{Results}
\label{sec:results}

We first compare the classification performance of the five models on the common test set, then examine how their results change when the analyses are repeated in a second computing environment. Together, these comparisons evaluate the trade-off between photon recovery and hadronic rejection as well as the stability of each model across runs. Table~\ref{tab:model_metrics} summarizes the performance metrics for the baseline and repeated runs.
\begin{table}
    \centering
    \begin{tabular}{ l | c | c | c | c }
        \hline
        \textbf{Model} & \textbf{Recall} & \textbf{Precision} & \textbf{Selectivity} & \textbf{Balanced Accuracy} \\ 
        \hline
        AdaBoost      & 0.287 & 0.936 & 0.997 & 0.642 \\
        AdaBoost-R    & 0.287 & 0.936 & 0.997 & 0.642 \\
        Decision Tree & 0.631 & 0.611 & 0.939 & 0.785 \\
        Decision Tree-R & 0.631 & 0.611 & 0.939 & 0.785 \\
        Random Forest & 0.537 & 0.940 & 0.995 & 0.766 \\
        Random Forest-R & 0.537 & 0.940 & 0.995 & 0.766 \\
        FCNN1         & 0.658 & 0.589 & 0.931 & 0.794 \\
        FCNN1-R       & 0.729 & 0.525 & 0.900 & 0.814 \\
        FCNN2         & 0.876 & 0.598 & 0.911 & 0.893 \\
        FCNN2-R       & 0.871 & 0.610 & 0.916 & 0.893 \\
        \hline 
    \end{tabular}
    \caption{Photon--nucleus classification performance on the common toy-model test set. Photons are the positive class. Reported metrics are recall (fraction of true photons correctly identified), precision (fraction of predicted photons that are true photons), selectivity (fraction of true nuclei correctly identified), and balanced accuracy, defined as the mean of recall and selectivity. The suffix ``-R'' denotes the repeated run in a second computing environment.}
    \label{tab:model_metrics}
\end{table}

\subsection{Classification performance}
\label{sec:baseline}

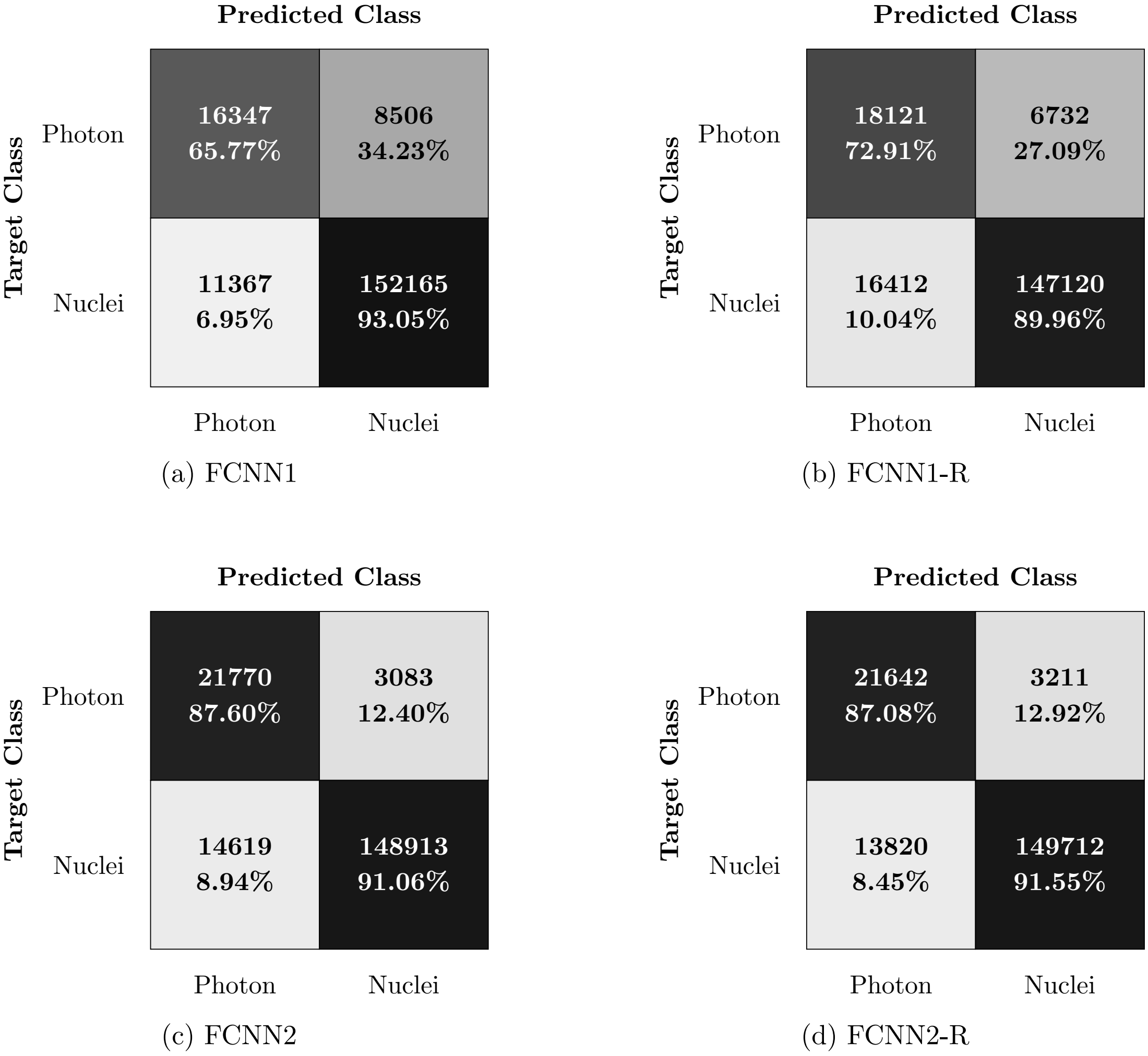
\begin{figure}
    \centering

    \begin{subfigure}{0.45\textwidth}
        \centering
        \resizebox{\textwidth}{!}{\def\myConfMat{{
{16347, 8506}, 
{11367, 152165}, 
}}

\def\myPercents{{
{65.77, 34.23}, 
{6.95, 93.05},
}}

\def\numClasses{2} 
\def\myScale{2.5} 

\begin{tikzpicture}[scale = \myScale]
\tikzset{vertical label/.style={rotate=90,anchor=center}}

\newcommand{\getName}[1]{%
    \ifcase#1 Photon\or Nuclei\fi%
}

\foreach \y in {1,...,\numClasses} 
{
    \node [anchor=east] at (0.4, -\y) {\getName{\numexpr\y-1\relax}}; 
    
    \foreach \x in {1,...,\numClasses}  
    {
        \begin{scope}[shift={(\x, -\y)}]
            \pgfmathparse{\myConfMat[\y-1][\x-1]}
            \pgfmathtruncatemacro{\r}{\pgfmathresult}
            
            \pgfmathparse{\myPercents[\y-1][\x-1]}
            \pgfmathsetmacro{\p}{\pgfmathresult}
            
            \pgfmathtruncatemacro{\pfill}{\p}

            \ifnum\pfill>50 \def\txtcol{white} \else \def\txtcol{black} \fi
            
            \node[
                draw, 
                text=\txtcol, 
                align=center, 
                fill=black!\pfill, 
                minimum size=10mm * \myScale, 
                inner sep=0, 
                font=\bfseries,
                ] (C) {\r\\\p\%}; 
            
            \ifnum\y=\numClasses
                \node [anchor=north] at (0, -0.6) {\getName{\numexpr\x-1\relax}};
            \fi
        \end{scope}
    }
}   

\node [vertical label] at (-0.3, -1.5) {\textbf{Target Class}};
\node [anchor=south] at (1.5, -0.4) {\textbf{Predicted Class}};

\end{tikzpicture}}
        \caption{FCNN1}
    \end{subfigure}%
    \hfill
    \begin{subfigure}{0.45\textwidth}
        \centering
        \resizebox{\textwidth}{!}{\def\myConfMat{{
{18121, 6732}, 
{16412, 147120}, 
}}

\def\myPercents{{
{72.91, 27.09}, 
{10.04, 89.96},
}}

\def\numClasses{2} 
\def\myScale{2.5} 

\begin{tikzpicture}[scale = \myScale]
\tikzset{vertical label/.style={rotate=90,anchor=center}}

\newcommand{\getName}[1]{%
    \ifcase#1 Photon\or Nuclei\fi%
}

\foreach \y in {1,...,\numClasses} 
{
    \node [anchor=east] at (0.4, -\y) {\getName{\numexpr\y-1\relax}}; 
    
    \foreach \x in {1,...,\numClasses}  
    {
        \begin{scope}[shift={(\x, -\y)}]
            \pgfmathparse{\myConfMat[\y-1][\x-1]}
            \pgfmathtruncatemacro{\r}{\pgfmathresult}
            
            \pgfmathparse{\myPercents[\y-1][\x-1]}
            \pgfmathsetmacro{\p}{\pgfmathresult}
            
            \pgfmathtruncatemacro{\pfill}{\p}

            \ifnum\pfill>50 \def\txtcol{white} \else \def\txtcol{black} \fi
            
            \node[
                draw, 
                text=\txtcol, 
                align=center, 
                fill=black!\pfill, 
                minimum size=10mm * \myScale, 
                inner sep=0, 
                font=\bfseries,
                ] (C) {\r\\\p\%}; 
            
            \ifnum\y=\numClasses
                \node [anchor=north] at (0, -0.6) {\getName{\numexpr\x-1\relax}};
            \fi
        \end{scope}
    }
}   

\node [vertical label] at (-0.3, -1.5) {\textbf{Target Class}};
\node [anchor=south] at (1.5, -0.4) {\textbf{Predicted Class}};

\end{tikzpicture}}
        \caption{FCNN1-R}
    \end{subfigure}%

    \vspace{0.8cm}

        \begin{subfigure}{0.45\textwidth}
        \centering
        \resizebox{\textwidth}{!}{\def\myConfMat{{
{21770, 3083}, 
{14619, 148913}, 
}}

\def\myPercents{{
{87.60, 12.40}, 
{8.94, 91.06},
}}

\def\numClasses{2} 
\def\myScale{2.5} 

\begin{tikzpicture}[scale = \myScale]
\tikzset{vertical label/.style={rotate=90,anchor=center}}

\newcommand{\getName}[1]{%
    \ifcase#1 Photon\or Nuclei\fi%
}

\foreach \y in {1,...,\numClasses} 
{
    \node [anchor=east] at (0.4, -\y) {\getName{\numexpr\y-1\relax}}; 
    
    \foreach \x in {1,...,\numClasses}  
    {
        \begin{scope}[shift={(\x, -\y)}]
            \pgfmathparse{\myConfMat[\y-1][\x-1]}
            \pgfmathtruncatemacro{\r}{\pgfmathresult}
            
            \pgfmathparse{\myPercents[\y-1][\x-1]}
            \pgfmathsetmacro{\p}{\pgfmathresult}
            
            \pgfmathtruncatemacro{\pfill}{\p}

            \ifnum\pfill>50 \def\txtcol{white} \else \def\txtcol{black} \fi
            
            \node[
                draw, 
                text=\txtcol, 
                align=center, 
                fill=black!\pfill, 
                minimum size=10mm * \myScale, 
                inner sep=0, 
                font=\bfseries,
                ] (C) {\r\\\p\%}; 
            
            \ifnum\y=\numClasses
                \node [anchor=north] at (0, -0.6) {\getName{\numexpr\x-1\relax}};
            \fi
        \end{scope}
    }
}   

\node [vertical label] at (-0.3, -1.5) {\textbf{Target Class}};
\node [anchor=south] at (1.5, -0.4) {\textbf{Predicted Class}};

\end{tikzpicture}}
        \caption{FCNN2}
    \end{subfigure}
    \hfill
    \begin{subfigure}{0.45\textwidth}
        \centering
        \resizebox{\textwidth}{!}{\def\myConfMat{{
{21642, 3211}, 
{13820, 149712}, 
}}

\def\myPercents{{
{87.08, 12.92}, 
{8.45, 91.55},
}}

\def\numClasses{2} 
\def\myScale{2.5} 

\begin{tikzpicture}[scale = \myScale]
\tikzset{vertical label/.style={rotate=90,anchor=center}}

\newcommand{\getName}[1]{%
    \ifcase#1 Photon\or Nuclei\fi%
}

\foreach \y in {1,...,\numClasses} 
{
    \node [anchor=east] at (0.4, -\y) {\getName{\numexpr\y-1\relax}}; 
    
    \foreach \x in {1,...,\numClasses}  
    {
        \begin{scope}[shift={(\x, -\y)}]
            \pgfmathparse{\myConfMat[\y-1][\x-1]}
            \pgfmathtruncatemacro{\r}{\pgfmathresult}
            
            \pgfmathparse{\myPercents[\y-1][\x-1]}
            \pgfmathsetmacro{\p}{\pgfmathresult}
            
            \pgfmathtruncatemacro{\pfill}{\p}

            \ifnum\pfill>50 \def\txtcol{white} \else \def\txtcol{black} \fi
            
            \node[
                draw, 
                text=\txtcol, 
                align=center, 
                fill=black!\pfill, 
                minimum size=10mm * \myScale, 
                inner sep=0, 
                font=\bfseries,
                ] (C) {\r\\\p\%}; 
            
            \ifnum\y=\numClasses
                \node [anchor=north] at (0, -0.6) {\getName{\numexpr\x-1\relax}};
            \fi
        \end{scope}
    }
}   

\node [vertical label] at (-0.3, -1.5) {\textbf{Target Class}};
\node [anchor=south] at (1.5, -0.4) {\textbf{Predicted Class}};

\end{tikzpicture}}
        \caption{FCNN2-R}
    \end{subfigure}

    \caption{Comparison of confusion matrices for neural network model performance.}
    \label{fig:confusion_matrices_NN}
\end{figure}

Figures~\ref{fig:confusion_matrices_simple} and \ref{fig:confusion_matrices_NN} show the confusion matrices for the five baseline models. The models exhibit clear trade-offs between retaining photon events and rejecting hadronic background. AdaBoost provides the highest selectivity (0.9970) and high precision (0.9363), but identifies only 28.66\% of the true photons, with 7,123 true positives and 17,730 false negatives. Random Forest achieves the highest precision (0.9400) and similarly high selectivity (0.9948), while increasing recall to 0.5367. Random Forest also identifies 13,339 photons while misclassifying only 851 hadronic events as photons.

\begin{figure}[ht]
    \centering
    
    \begin{subfigure}{0.45\textwidth}
        \centering
        \resizebox{\textwidth}{!}{\def\myConfMat{{
{7123, 17730}, 
{485, 163047}, 
}}

\def\myPercents{{
{28.7, 71.3}, 
{0.3, 99.7},
}}

\def\numClasses{2} 
\def\myScale{2.5} 

\begin{tikzpicture}[scale = \myScale]
\tikzset{vertical label/.style={rotate=90,anchor=center}}

\newcommand{\getName}[1]{%
    \ifcase#1 Photon\or Nuclei\fi%
}

\foreach \y in {1,...,\numClasses} 
{
    \node [anchor=east] at (0.4, -\y) {\getName{\numexpr\y-1\relax}}; 
    
    \foreach \x in {1,...,\numClasses}  
    {
        \begin{scope}[shift={(\x, -\y)}]
            \pgfmathparse{\myConfMat[\y-1][\x-1]}
            \pgfmathtruncatemacro{\r}{\pgfmathresult}
            
            \pgfmathparse{\myPercents[\y-1][\x-1]}
            \pgfmathsetmacro{\p}{\pgfmathresult}
            
            \pgfmathtruncatemacro{\pfill}{\p}

            \ifnum\pfill>50 \def\txtcol{white} \else \def\txtcol{black} \fi
            
            \node[
                draw, 
                text=\txtcol, 
                align=center, 
                fill=black!\pfill, 
                minimum size=10mm * \myScale, 
                inner sep=0, 
                font=\bfseries,
                ] (C) {\r\\\p\%}; 
            
            \ifnum\y=\numClasses
                \node [anchor=north] at (0, -0.6) {\getName{\numexpr\x-1\relax}};
            \fi
        \end{scope}
    }
}   

\node [vertical label] at (-0.3, -1.5) {\textbf{Target Class}};
\node [anchor=south] at (1.5, -0.4) {\textbf{Predicted Class}};

\end{tikzpicture}}
        \caption{AdaBoost (AB)}
    \end{subfigure}
    \hfill
    \begin{subfigure}{0.45\textwidth}
        \centering
        \resizebox{\textwidth}{!}{\def\myConfMat{{
{7123, 17730}, 
{485, 163047}, 
}}

\def\myPercents{{
{28.7, 71.3}, 
{0.3, 99.7},
}}

\def\numClasses{2} 
\def\myScale{2.5} 

\begin{tikzpicture}[scale = \myScale]
\tikzset{vertical label/.style={rotate=90,anchor=center}}

\newcommand{\getName}[1]{%
    \ifcase#1 Photon\or Nuclei\fi%
}

\foreach \y in {1,...,\numClasses} 
{
    \node [anchor=east] at (0.4, -\y) {\getName{\numexpr\y-1\relax}}; 
    
    \foreach \x in {1,...,\numClasses}  
    {
        \begin{scope}[shift={(\x, -\y)}]
            \pgfmathparse{\myConfMat[\y-1][\x-1]}
            \pgfmathtruncatemacro{\r}{\pgfmathresult}
            
            \pgfmathparse{\myPercents[\y-1][\x-1]}
            \pgfmathsetmacro{\p}{\pgfmathresult}
            
            \pgfmathtruncatemacro{\pfill}{\p}

            \ifnum\pfill>50 \def\txtcol{white} \else \def\txtcol{black} \fi
            
            \node[
                draw, 
                text=\txtcol, 
                align=center, 
                fill=black!\pfill, 
                minimum size=10mm * \myScale, 
                inner sep=0, 
                font=\bfseries,
                ] (C) {\r\\\p\%}; 
            
            \ifnum\y=\numClasses
                \node [anchor=north] at (0, -0.6) {\getName{\numexpr\x-1\relax}};
            \fi
        \end{scope}
    }
}   

\node [vertical label] at (-0.3, -1.5) {\textbf{Target Class}};
\node [anchor=south] at (1.5, -0.4) {\textbf{Predicted Class}};

\end{tikzpicture}}
        \caption{AdaBoost-R (AB-R)}
    \end{subfigure}
    \vspace{0.8cm}

    \begin{subfigure}{0.45\textwidth}
        \centering
        \resizebox{\textwidth}{!}{\def\myConfMat{{
{15682, 9171}, 
{9979, 153553},
}}

\def\myPercents{{
{63.1, 36.9}, 
{6.1, 93.9},
}}

\def\numClasses{2} 
\def\myScale{2.5} 

\begin{tikzpicture}[scale = \myScale]
\tikzset{vertical label/.style={rotate=90,anchor=center}}

\newcommand{\getName}[1]{%
    \ifcase#1 Photon\or Nuclei\fi%
}

\foreach \y in {1,...,\numClasses} 
{
    \node [anchor=east] at (0.4, -\y) {\getName{\numexpr\y-1\relax}}; 
    
    \foreach \x in {1,...,\numClasses}  
    {
        \begin{scope}[shift={(\x, -\y)}]
            \pgfmathparse{\myConfMat[\y-1][\x-1]}
            \pgfmathtruncatemacro{\r}{\pgfmathresult}
            
            \pgfmathparse{\myPercents[\y-1][\x-1]}
            \pgfmathsetmacro{\p}{\pgfmathresult}
            
            \pgfmathtruncatemacro{\pfill}{\p}

            \ifnum\pfill>50 \def\txtcol{white} \else \def\txtcol{black} \fi
            
            \node[
                draw, 
                text=\txtcol, 
                align=center, 
                fill=black!\pfill, 
                minimum size=10mm * \myScale, 
                inner sep=0, 
                font=\bfseries,
                ] (C) {\r\\\p\%}; 
            
            \ifnum\y=\numClasses
                \node [anchor=north] at (0, -0.6) {\getName{\numexpr\x-1\relax}};
            \fi
        \end{scope}
    }
}   

\node [vertical label] at (-0.3, -1.5) {\textbf{Target Class}};
\node [anchor=south] at (1.5, -0.4) {\textbf{Predicted Class}};

\end{tikzpicture}}
        \caption{Decision Tree (DT)}
    \end{subfigure}%
    \hfill
    \begin{subfigure}{0.45\textwidth}
        \centering
        \resizebox{\textwidth}{!}{\def\myConfMat{{
{15682, 9171}, 
{9979, 153553},
}}

\def\myPercents{{
{63.1, 36.9}, 
{6.1, 93.9},
}}

\def\numClasses{2} 
\def\myScale{2.5} 

\begin{tikzpicture}[scale = \myScale]
\tikzset{vertical label/.style={rotate=90,anchor=center}}

\newcommand{\getName}[1]{%
    \ifcase#1 Photon\or Nuclei\fi%
}

\foreach \y in {1,...,\numClasses} 
{
    \node [anchor=east] at (0.4, -\y) {\getName{\numexpr\y-1\relax}}; 
    
    \foreach \x in {1,...,\numClasses}  
    {
        \begin{scope}[shift={(\x, -\y)}]
            \pgfmathparse{\myConfMat[\y-1][\x-1]}
            \pgfmathtruncatemacro{\r}{\pgfmathresult}
            
            \pgfmathparse{\myPercents[\y-1][\x-1]}
            \pgfmathsetmacro{\p}{\pgfmathresult}
            
            \pgfmathtruncatemacro{\pfill}{\p}

            \ifnum\pfill>50 \def\txtcol{white} \else \def\txtcol{black} \fi
            
            \node[
                draw, 
                text=\txtcol, 
                align=center, 
                fill=black!\pfill, 
                minimum size=10mm * \myScale, 
                inner sep=0, 
                font=\bfseries,
                ] (C) {\r\\\p\%}; 
            
            \ifnum\y=\numClasses
                \node [anchor=north] at (0, -0.6) {\getName{\numexpr\x-1\relax}};
            \fi
        \end{scope}
    }
}   

\node [vertical label] at (-0.3, -1.5) {\textbf{Target Class}};
\node [anchor=south] at (1.5, -0.4) {\textbf{Predicted Class}};

\end{tikzpicture}}
        \caption{Decision Tree-R (DT-R)}
    \end{subfigure}%
    \vspace{0.8cm}

        \begin{subfigure}{0.45\textwidth}
        \centering
        \resizebox{\textwidth}{!}{\def\myConfMat{{
{13339, 11514}, 
{851, 162681}, 
}}

\def\myPercents{{
{53.7, 46.3}, 
{0.5, 99.5},
}}

\def\numClasses{2} 
\def\myScale{2.5} 

\begin{tikzpicture}[scale = \myScale]
\tikzset{vertical label/.style={rotate=90,anchor=center}}

\newcommand{\getName}[1]{%
    \ifcase#1 Photon\or Nuclei\fi%
}

\foreach \y in {1,...,\numClasses} 
{
    \node [anchor=east] at (0.4, -\y) {\getName{\numexpr\y-1\relax}}; 
    
    \foreach \x in {1,...,\numClasses}  
    {
        \begin{scope}[shift={(\x, -\y)}]
            \pgfmathparse{\myConfMat[\y-1][\x-1]}
            \pgfmathtruncatemacro{\r}{\pgfmathresult}
            
            \pgfmathparse{\myPercents[\y-1][\x-1]}
            \pgfmathsetmacro{\p}{\pgfmathresult}
            
            \pgfmathtruncatemacro{\pfill}{\p}

            \ifnum\pfill>50 \def\txtcol{white} \else \def\txtcol{black} \fi
            
            \node[
                draw, 
                text=\txtcol, 
                align=center, 
                fill=black!\pfill, 
                minimum size=10mm * \myScale, 
                inner sep=0, 
                font=\bfseries,
                ] (C) {\r\\\p\%}; 
            
            \ifnum\y=\numClasses
                \node [anchor=north] at (0, -0.6) {\getName{\numexpr\x-1\relax}};
            \fi
        \end{scope}
    }
}   

\node [vertical label] at (-0.3, -1.5) {\textbf{Target Class}};
\node [anchor=south] at (1.5, -0.4) {\textbf{Predicted Class}};

\end{tikzpicture}}
        \caption{Random Forest (RF)}
    \end{subfigure}
    \hfill
    \begin{subfigure}{0.45\textwidth}
        \centering
        \resizebox{\textwidth}{!}{\def\myConfMat{{
{13339, 11514}, 
{851, 162681}, 
}}

\def\myPercents{{
{53.7, 46.3}, 
{0.5, 99.5},
}}

\def\numClasses{2} 
\def\myScale{2.5} 

\begin{tikzpicture}[scale = \myScale]
\tikzset{vertical label/.style={rotate=90,anchor=center}}

\newcommand{\getName}[1]{%
    \ifcase#1 Photon\or Nuclei\fi%
}

\foreach \y in {1,...,\numClasses} 
{
    \node [anchor=east] at (0.4, -\y) {\getName{\numexpr\y-1\relax}}; 
    
    \foreach \x in {1,...,\numClasses}  
    {
        \begin{scope}[shift={(\x, -\y)}]
            \pgfmathparse{\myConfMat[\y-1][\x-1]}
            \pgfmathtruncatemacro{\r}{\pgfmathresult}
            
            \pgfmathparse{\myPercents[\y-1][\x-1]}
            \pgfmathsetmacro{\p}{\pgfmathresult}
            
            \pgfmathtruncatemacro{\pfill}{\p}

            \ifnum\pfill>50 \def\txtcol{white} \else \def\txtcol{black} \fi
            
            \node[
                draw, 
                text=\txtcol, 
                align=center, 
                fill=black!\pfill, 
                minimum size=10mm * \myScale, 
                inner sep=0, 
                font=\bfseries,
                ] (C) {\r\\\p\%}; 
            
            \ifnum\y=\numClasses
                \node [anchor=north] at (0, -0.6) {\getName{\numexpr\x-1\relax}};
            \fi
        \end{scope}
    }
}   

\node [vertical label] at (-0.3, -1.5) {\textbf{Target Class}};
\node [anchor=south] at (1.5, -0.4) {\textbf{Predicted Class}};

\end{tikzpicture}}
        \caption{Random Forest-R (RF-R)}
    \end{subfigure}

    \caption{Comparison of confusion matrices for simple model performance.}
    \label{fig:confusion_matrices_simple}

\end{figure}

The Decision Tree increases recall further to 0.6310, but with substantially lower precision (0.6111) and selectivity (0.9390). FCNN1 reaches a recall of 0.6577, with a precision of 0.5898 and selectivity of 0.9305. FCNN2 most strongly favors the high recall we emphasize in this study. It correctly identifies 21,770 of 24,853 photons, corresponding to the highest recall (0.8760) and balanced accuracy (0.8933) among the baseline models. This increased photon recovery is accompanied by substantially more hadronic misclassification: 14,619 hadronic events are misclassified as photons, giving a precision of 0.5983 and selectivity of 0.9106.

No model dominates all four metrics. Random Forest provides the cleanest photon selection among the higher-recall methods, with the highest precision and near-maximal hadronic rejection. FCNN2 retains the largest fraction of true photons and has the highest balanced accuracy, but accepts substantially more background. The preferred operating point therefore depends on how strongly later source-based selections can reduce hadronic contamination.

\subsection{Run-to-run stability}
\label{sec:stability}

To evaluate run-to-run stability, we compare each baseline model with its corresponding repeated run. Table~\ref{tab:repeat_run_changes} summarizes the changes in the aggregate confusion-matrix counts and derived metrics.

\begin{table}[t]
    \centering

    \begin{tabular}{lrrrr}
        \hline
        \textbf{Run pair}
        & $\Delta\mathrm{TP}$
        & $\Delta\mathrm{FN}$
        & $\Delta\mathrm{FP}$
        & $\Delta\mathrm{TN}$ \\
        \hline
        AB-R $-$ AB       &     0 &     0 &     0 &     0 \\
        DT-R $-$ DT       &     0 &     0 &     0 &     0 \\
        RF-R $-$ RF       &     0 &     0 &     0 &     0 \\
        FCNN1-R $-$ FCNN1 & +1774 & -1774 & +5045 & -5045 \\
        FCNN2-R $-$ FCNN2 &  -128 &  +128 &  -799 &  +799 \\
        \hline
    \end{tabular}

    \vspace{0.8em}

    \begin{tabular}{lrrrr}
        \hline
        \textbf{Run pair}
        & $\Delta\mathrm{Recall}$
        & $\Delta\mathrm{Precision}$
        & $\Delta\mathrm{Selectivity}$
        & $\Delta\mathrm{BA}$ \\
        \hline
        AB-R $-$ AB       &  0.000 &  0.000 &  0.000 &  0.000 \\
        DT-R $-$ DT       &  0.000 &  0.000 &  0.000 &  0.000 \\
        RF-R $-$ RF       &  0.000 &  0.000 &  0.000 &  0.000 \\
        FCNN1-R $-$ FCNN1 & +0.071 & -0.065 & -0.031 & +0.020 \\
        FCNN2-R $-$ FCNN2 & -0.005 & +0.012 & +0.005 & -0.0001 \\
        \hline
    \end{tabular}

    \caption{
    Changes in aggregate classification results between each baseline model
    and its repeated run. Differences are calculated as the repeated-run value
    minus the corresponding baseline value. Photons are treated as the positive
    class. The unchanged aggregate counts for AB, DT, and RF do not by
    themselves establish event-by-event agreement between the corresponding
    prediction lists.
    }
    \label{tab:repeat_run_changes}
\end{table}

AdaBoost, Decision Tree, and Random Forest reproduce identical aggregate confusion matrices in the second environment. Their true-positive, false-negative, false-positive, and true-negative counts are unchanged, and consequently all four reported performance metrics are identical between the baseline and repeated runs. These results establish aggregate consistency for this single repeated run, but do not by themselves prove event-by-event identity or general stability across hardware and software platforms.

The FCNN results show different levels of cross-environment stability. FCNN2 remains close to its original operating point. Its recall decreases from 0.8760 to 0.8708, while precision increases from 0.5983 to 0.6103 and selectivity increases from 0.9106 to 0.9155. Balanced accuracy changes only from 0.8933 to 0.8931. At the confusion-matrix level, FCNN2-R identifies 128 fewer photons and produces 799 fewer false positives than FCNN2. Thus, FCNN2 retains essentially the same overall balance between photon recovery and hadron rejection, although its aggregate results are not identical between environments.

FCNN1 exhibits a substantially larger shift. Recall increases from 0.6577 to 0.7291, corresponding to 1,774 additional correctly identified photons, while precision decreases from 0.5898 to 0.5247 and selectivity decreases from 0.9305 to 0.8996. The number of false positives increases from 11,367 to 16,412, an increase of 5,045 events. Balanced accuracy increases from 0.7941 to 0.8144, but this change reflects a shift in operating point rather than an improvement across all metrics: FCNN1-R retains more photons while also admitting substantially more hadronic background.

Within the limited repeated-run study, the tree-based methods show unchanged aggregate performance, FCNN2 shows small changes, and FCNN1 shows the largest shift. A broader reproducibility study would require multiple seeds, repeated training runs, and controlled comparisons across a wider range of hardware and software environments.

\section{Discussion}
\label{sec:discussion}

Our evaluation reveals distinct trade-offs across model classes, summarized below:

Decision Tree (DT): Provides the highest single-model transparency and immediate interpretability via decision splits. It achieves solid initial recall ($0.6310$), but suffers from the lowest selectivity ($0.9390$) and precision ($0.6111$) among the baselines, making it prone to high false-positive rates.

AdaBoost (AB): Reaches high selectivity ($0.9970$) and precision ($0.9363$), but fails as an initial stage selector because of poor photon recall ($0.2866$), discarding over $70\%$ of true signal events.

Random Forest (RF): Offers the strongest overall balance for clean selection, achieving the highest precision ($0.9400$) and high selectivity ($0.9948$) while maintaining moderate recall ($0.5367$). It trains rapidly, provides inherent feature-importance rankings, and produces identical aggregate results in the two computing environments tested.

Neural Networks (FCNN2): FCNN2 delivers the highest photon recovery ($0.8760$ recall) and balanced accuracy ($0.8933$), making it a promising candidate at the first stage of an inclusive multi-step search. However, this gain requires substantial hyperparameter fine-tuning time, yields lower precision ($0.5983$), and introduces minor run-to-run metric shifts across hardware platforms that potentially arise from GPU non-determinism and active dropout.

As stated earlier, high recall is valuable because a missed photon cannot be restored by later cuts. This consideration favors FCNN2 as an initial inclusive selector. The corresponding false-positive rate, however, is much larger than that of Random Forest. Because real PeV photons are expected to be far rarer than the 13.19\% photon fraction in the toy test sample, the reported precision values cannot be transferred directly to experimental data. Under a much smaller physical photon fraction, even a modest false-positive rate could dominate the selected sample. Random Forest may therefore be preferable when subsequent directional or quality selections cannot suppress the remaining hadronic background sufficiently.

The stability results should also be interpreted narrowly. The unchanged aggregate metrics for AB, DT, and RF come from one repeated PC run, not from a large ensemble of controlled trials. FCNN2 changes little in aggregate, while FCNN1 moves to a more permissive operating point. These differences may reflect initialization, minibatch ordering, dropout, numerical implementation, or environment-specific effects; the present design cannot isolate those causes.

Several features of the study limit its direct physical interpretation. The toy generator reproduces one-dimensional feature distributions and approximates dependence through a covariance matrix in Gaussianized space. The fixed toy files are therefore useful for comparing implemented pipelines under common conditions, but they are not substitutes for independent, full-detector Monte Carlo data. 

The FCNN comparison is likewise a comparison of complete pipelines rather than a controlled test of a single architectural choice. The networks differ in class balancing, batch normalization, initialization, scaling, loss implementation, and the extent of random-seed control. FCNN1 uses a custom focal loss applied to the average loss over each batch. FCNN2 applies its focal loss separately to each event. In FCNN2, dropout remained active during validation and testing, so repeated evaluations of the same trained model could produce slightly different probabilities. We used a common photon-probability threshold of 0.30 for both FCNNs because it favored higher recall while still retaining useful precision and selectivity. Because this threshold was chosen after training by comparing operating points, the resulting metrics should be interpreted as benchmark results for this dataset rather than as a fully independent performance test.

Before any application to experimental data, the analysis should be repeated with preprocessing, deterministic evaluation, a threshold fixed using an independent validation procedure, multiple random seeds, and broader environment checks. Performance should also be studied as a function of energy, geometry, and nuclear species, and should include low-false-positive operating curves, calibration, simulation systematics, and tests on independent full detector Monte Carlo.

\section{Conclusions and outlook}
\label{sec:conclusions}
The recent detection of photons beyond $0.1$~PeV has renewed interest in whether air-shower observatories that are optimized for detecting hadronic cosmic rays can reliably classify PeV photons. In this work, we focused on an earlier step: testing classification performance under controlled conditions using a toy dataset designed to reproduce the marginal distributions of reconstructed observables and approximate their dependence structure. Using physically motivated geometric, longitudinal, light-composition, and detector-response features, we compared several machine-learning methods for separating photon-induced from nucleus-induced air showers. 

It is important to emphasize that this study serves primarily as a proof of concept demonstrating the feasibility and trade-offs of machine-learning classifiers for identifying rare PeV photons in fluorescence-detector data. While machine-learning models—particularly deep neural networks—demonstrate high potential for recovering photon primaries embedded in hadronic backgrounds, substantial methodological and detector-level work remains before applying these tools to experimental data.

In one repeated PC run, the aggregate AB, DT, and RF confusion matrices are unchanged. FCNN2 shows small metric shifts, whereas FCNN1 shows a larger change in operating point. These observations provide an initial stability check, not a general demonstration of hardware-independent reproducibility. A full study would require repeated seeds and controlled runs across more varied hardware and software environments.

This work is not a search for PeV photons in Telescope Array data, and no astrophysical claim is made. It establishes a controlled benchmark and documents the limitations of the implemented pipelines. Future work must address the toy-to-detector domain gap, threshold selection, deterministic FCNN evaluation, detector systematics, and performance on independent full simulations before these methods can be used to identify photon candidates or set flux limits in experimental data.

\section*{Data and software availability}
The fixed toy training and test datasets, per-event model outputs, and analysis scripts used to calculate the reported confusion matrices and metrics are available from the corresponding author upon reasonable request.

\appendix

\section{Feature definitions}
\label{app:features}
This appendix defines the reconstructed fluorescence-detector (FD) observables used as input features for the machine-learning models described in section~3. All quantities are derived from standard TALE FD reconstruction procedures, including geometric timing fits and Gaisser--Hillas longitudinal profile fits ~\cite{2018ApJ...865...74A}

Unless otherwise stated, angles are measured in degrees, energy in EeV, and slant depths in g/cm$^2$. Distance units are specified for each feature.

\subsection{Geometric parameters}

\begin{figure}[b]
    \centering
    \includegraphics[width=0.55\textwidth]{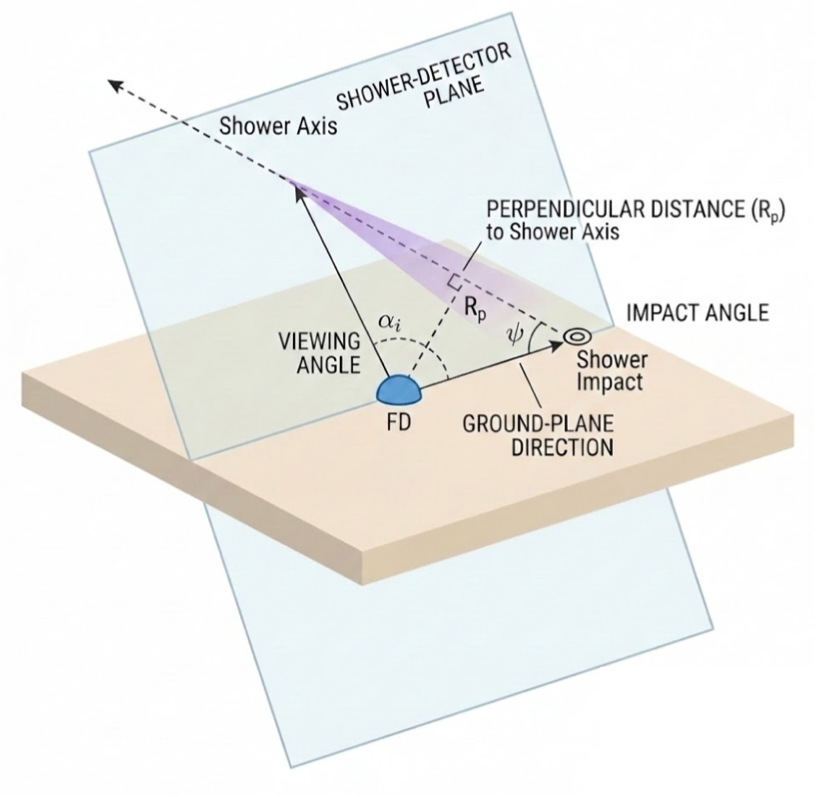}
    \caption{
    Illustration of $R_p$ and $\psi$ for an extensive air shower detected by a fluorescence detector. Adapted from ref.~\cite{ta_energy_spectrum}.
    }
    \label{fig:eas_geometry}
\end{figure}

\paragraph{\texttt{xcore}, \texttt{ycore}}
Reconstructed ground impact position of the shower axis in the detector coordinate system. These represent the location where the reconstructed shower axis intersects the ground (at the surface-detector level). Coordinates are expressed in kilometers.

\paragraph{\texttt{th} ($\theta$, zenith angle)}
Angle between the shower axis and the local vertical direction, where $\theta = 0^\circ$ corresponds to a vertically downward event. Larger $\theta$ implies longer atmospheric path length and therefore greater slant-depth development.

\paragraph{\texttt{phi} ($\phi$, azimuth angle)}
Arrival direction of the shower projected onto the horizontal plane. Defined such that east corresponds to $0^\circ$, increasing counterclockwise toward north. This parameter encodes directional information relevant for exposure and anisotropy studies.

\paragraph{\texttt{rp} ($R_p$, impact parameter)}
The perpendicular distance from the FD to the shower axis, treated geometrically as a line in three dimensions (Figure~\ref{fig:eas_geometry}). It is obtained from the timing fit within the shower--detector plane (SDP) reconstruction and is measured in meters. Physically, $R_p$ sets the overall light-intensity scale at the detector through inverse-distance effects.

\paragraph{\texttt{psi} ($\psi$, shower angle)}
Angle of the shower axis within the SDP, measured from the horizontal ground plane upward to the shower track (Figure~\ref{fig:eas_geometry}). Together with $R_p$, this parameter determines the shower geometry from the timing relation
\begin{equation}
t_i = t_0 + \frac{R_p}{c} 
\tan\!\left(\frac{\pi - \psi - \chi_i}{2}\right),
\end{equation}
where $t_i$ and $\chi_i$ are the trigger time and pointing direction of pixel $i$, respectively, $c$ is the speed of light, and $t_0$ is the time at closest approach. Angles are converted to radians when used in the timing equation.

\subsection{Longitudinal shower development}

These parameters describe the evolution of the charged-particle cascade along slant depth $X$, obtained from a Gaisser--Hillas fit.

\paragraph{\texttt{xf} ($X_{\mathrm{first}}$)}
Slant depth at which the shower is first observed by the detector, in g/cm$^2$. This is not the first interaction depth, but the earliest reconstructed depth point in the observed profile.

\paragraph{\texttt{xm} ($X_{\max}$)}
Slant depth of shower maximum, i.e., the depth at which the number of charged particles reaches its peak,
\begin{equation}
\left.\frac{\mathrm{d}N}{\mathrm{d}X}\right|_{X=X_{\max}} = 0.
\end{equation}
Photon-induced showers typically develop deeper in the atmosphere (larger $X_{\max}$) than hadron-induced showers of the same primary energy; similarly, showers from lighter nuclei develop deeper than those from heavier nuclei of equal energy.

\paragraph{\texttt{dxm} ($dx_m$)}
Uncertainty in the reconstructed $X_{\max}$, obtained from the profile-fit covariance matrix, in g/cm$^2$.

\paragraph{\texttt{xl} ($X_{\mathrm{last}}$)}
Largest slant depth observed in the event. Represents the deepest point of the reconstructed shower track and constrains how completely the shower is observed.

\paragraph{\texttt{en}}
Reconstructed primary energy in EeV. Derived from the calorimetric energy obtained from the longitudinal fit with corrections for invisible energy.

\paragraph{\texttt{sz}}
Shower size parameter proportional to the total number of secondary particles, scaled by $10^9$. This acts as a proxy for cascade magnitude and correlates strongly with energy.

\subsection{Fit-quality parameters}

\paragraph{\texttt{c2t}}
The $\chi^2$ value of the timing fit used in the geometric reconstruction (dimensionless). Larger values indicate poorer agreement between measured and modeled arrival times.

\paragraph{\texttt{c2p}}
The $\chi^2$ value of the longitudinal profile (Gaisser--Hillas) fit (dimensionless). Measures goodness-of-fit of the reconstructed shower development.

\subsection{Light-composition fractions}

The FD signal consists of a mixture of fluorescence and Cherenkov light contributions.

\paragraph{\texttt{fscin} ($f_{\mathrm{scin}}$)}
Fraction of detected light attributed to fluorescence (sometimes referred to as scintillation in reconstruction output), stored as a dimensionless fraction between 0 and 1.

\paragraph{\texttt{fckov} ($f_{\mathrm{ckov}}$)}
Fraction of light attributed to direct and scattered Cherenkov emission, stored as a dimensionless fraction between 0 and 1.

\paragraph{\texttt{fscat} ($f_{\mathrm{scat}}$)}
Fraction of light attributed to atmospheric scattering (primarily Rayleigh scattering), stored as a dimensionless fraction between 0 and 1. Typically small for events measured by ground-based detectors in the 1--10 PeV regime.

\subsection{Detector-response parameters}

\paragraph{\texttt{mir\_id}}
Identifier for the FD mirror whose PMTs first triggered in the event. Encodes coarse geometric information about viewing direction.

\paragraph{\texttt{mir\_nmir}}
Number of FD detectors participating in the event reconstruction. Larger values correspond to longer or more extended tracks across the field of view.

\paragraph{\texttt{mir\_ngtube}}
Number of ``good'' FD photomultiplier tubes (PMTs) contributing to the event. A tube is considered good if its signal exceeds $3\sigma$ above background and is not spatially or temporally isolated.

\bigskip

The full feature vector combines geometric parameters, longitudinal development variables, fit-quality metrics, light-composition fractions, and detector-response quantities. Together, these observables encode differences between photon-induced electromagnetic cascades and hadronic air showers, particularly in depth of maximum, profile shape, and light composition, forming the basis of the classification study presented in this work.

\section{FCNN hyperparameters and training details}
\label{app:hyperparameters}
This appendix records the two FCNN pipelines as implemented for the reported toy-data results. FCNN1 was developed by J. Zvirzdin with generative-AI assistance; FCNN2 was developed independently by L. Pavlicek without such assistance.

\subsection{Inputs, splits, and scaling}

Both pipelines use the binary target \texttt{photon}, with 1 denoting a photon and 0 a nucleus, and the same 20 reconstructed inputs:
\begin{equation}
\begin{aligned}
\{&\texttt{xcore},\texttt{ycore},\texttt{th},\texttt{phi},\texttt{rp},\texttt{psi},\texttt{en},\texttt{xf},\texttt{xm},\texttt{dxm},\\
 &\texttt{c2t},\texttt{c2p},\texttt{xl},\texttt{sz},\texttt{fscin},\texttt{fckov},\texttt{fscat},\\
 &\texttt{mir\_id},\texttt{mir\_nmir},\texttt{mir\_ngtube}\}.
\end{aligned}
\end{equation}

The predefined training file contains 565,153 events. Each FCNN reserves 10\% of this file for validation, leaving 508,637 events in the raw training subset and 56,516 in validation. FCNN1 uses a stratified split with seed 9. It then oversamples the photon class with replacement until both training classes contain 441,047 instances, giving 882,094 training instances per epoch. FCNN2 uses \texttt{random\_state=9} without stratification and applies no resampling.

Both pipelines standardize each input using its fitted mean and standard deviation:
\begin{equation}
z = \frac{x-\mu}{\sigma},
\end{equation}
where $x$ is the original feature value, $\mu$ and
$\sigma$ are its fitted mean and standard deviation,
and $z$ is the standard deviation. For FCNN1, $\mu$ and $\sigma$ are fitted to the balanced training sample. For FCNN2, they are fitted to the concatenated training and validation subsets, which is equivalent to using the full predefined training file. The independent test file is transformed but is not used to fit either scaler.

\subsection{Architectures}

Both networks have hidden-layer widths 256, 128, 64, and 32, followed by a two-node output layer. Each hidden layer uses a ReLU activation and dropout with probability $p=0.6$.

FCNN1 applies batch normalization after each linear hidden layer and uses Kaiming normal initialization for its linear weights. Its hidden-layer operation is
\begin{equation}
\mathbf{x}_{l+1}=\mathrm{Dropout}\!\left[\mathrm{ReLU}\!\left(\mathrm{BatchNorm}(W_l\mathbf{x}_l+\mathbf{b}_l)\right)\right].
\end{equation}
FCNN2 omits batch normalization and uses the default PyTorch initialization:
\begin{equation}
\mathbf{x}_{l+1}=\mathrm{Dropout}\!\left[\mathrm{ReLU}(W_l\mathbf{x}_l+\mathbf{b}_l)\right].
\end{equation}

\subsection{Loss functions and optimization}

Both models adopt focal loss, a way to penalize a neural network for wrong predictions. Focal loss scales standard cross-entropy loss by $(1 - p_t)^\gamma$, where $p_t$ is the predicted probability of the true class and the parameter $\gamma \ge 0$ controls how strongly the loss focuses on hard-to-classify events.

The implementations of focal loss vary slightly between models. We denote the resulting batch losses for FCNN1 and FCNN2 as $\mathcal{L}_1$ and $\mathcal{L}_2$, respectively. FCNN1 first computes the batch-mean cross-entropy $\bar C$, averaged over the $N$ events in a batch, and then applies
\begin{equation}
\mathcal{L}_{1}=\left(1-e^{-\bar C}\right)^{\gamma}\bar C.
\end{equation}
FCNN2 computes focal loss from scratch, applying it to each event before averaging. It obtains the probabilities $p_{i,t_i}$ assigned to the true classes $t_i$ for each event $i$, finds the individual losses, and then computes the mean focal loss over the batch:
\begin{equation}
\mathcal{L}_{2}=-\frac{1}{N}\sum_{i=1}^{N}
(1-p_{i,t_i})^{\gamma}\log p_{i,t_i}.
\end{equation}
Both variations use $\gamma = 2.0$ and yield identical losses for single events. They differ in whether focal weighting is applied before or after averaging the losses across a batch.

Both models use the Adam optimizer, a batch size of 32, a maximum of 50 epochs, mixed-precision GPU training, and a \texttt{ReduceLROnPlateau} scheduler with reduction factor 0.1 and patience 3. FCNN1 uses an initial learning rate of $10^{-3}$ and early-stopping patience 7. FCNN2 uses $10^{-4}$ and early-stopping patience 5. FCNN1 explicitly seeds NumPy, PyTorch, and CUDA with seed 9 and requests deterministic cuDNN behavior. FCNN2 also manually sets a random state of 9 for all PyTorch components and uses the same random state when reserving data for validation during data preprocessing.

\subsection{Evaluation and decision threshold}

The two programs use different output-node ordering internally, but both export a single photon probability per event. The final paper classifications were recomputed from these saved probabilities using
\begin{equation}
\widehat y_{\gamma}=1 \quad \mathrm{if} \quad p_{\gamma}\geq0.30,
\end{equation}
and $\widehat y_{\gamma}=0$ otherwise. The same threshold was used for FCNN1, FCNN1-R, FCNN2, and FCNN2-R.

FCNN1 switches to evaluation mode and disables gradient tracking during validation and testing. The archived FCNN2 program does not explicitly call \texttt{model.eval()} for validation or final inference. Its dropout layers therefore remain active, and the exported probabilities correspond to stochastic forward evaluations. The results in this paper report the event-level outputs generated by that implementation without retroactive alteration.

\acknowledgments
We thank the Telescope Array Collaboration and the Telescope Array Low-Energy Extension (TALE) teams for the reconstruction framework and simulation work that informed the feature space used in this study. The present analysis is intentionally limited to a synthetic benchmark and does not use Telescope Array event data.

We used PyTorch, scikit-learn, NumPy, pandas, Matplotlib, Google Colab, and related software during model development and analysis. Generative-AI systems, including ChatGPT, Gemini, and Claude, were used for code scaffolding and debugging during development of FCNN1 and for language and LaTeX editing. All generated material was reviewed, tested, and revised by the authors, who take responsibility for the methods, results, and manuscript.


\bibliographystyle{JHEP}
\bibliography{biblio}


\end{document}